\documentclass[twocolumn,superscriptaddress,longbibliography,aps,preprintnumbers]{revtex4-2}
 
\usepackage{graphicx,color}
\usepackage{xcolor}
\usepackage{bm,bbm,amsmath,amssymb,braket}
\usepackage{epstopdf}
\usepackage{relsize}
\usepackage{epstopdf}
\usepackage{comment}
\usepackage{soul}
\usepackage{float}
\usepackage{lipsum}
\usepackage[urlcolor=blue,colorlinks=true,citecolor=blue,
	linkcolor=red,pdfstartview={FitH},bookmarks=false]{hyperref}
\usepackage{MnSymbol}
\usepackage{stmaryrd}
\usepackage{mathtools}

\graphicspath{{Figures/}{./Figures/}{.}{./paper_figures/}}
\setstcolor{red}

\definecolor{purple}{rgb}{0.5, 0., 0.8}
 
\definecolor{persianblue}{rgb}{0.11, 0.22, 0.73}

\definecolor{darkred}{RGB}{182, 24, 24}

\begin{document}
 
\title{Fast Entanglement Spectroscopy Algorithm for Quantum Computers}
 
\author{Yousef Mafi}\email{Email: yousef.mafi@tuni.fi}
\affiliation{Computational Physics Laboratory, Physics Unit, Faculty of Engineering and Natural Sciences, Tampere University, P.O. Box 692, FI-33014 Tampere, Finland}
\affiliation{Helsinki Institute of Physics P.O. Box 64, FI-00014, Finland}
\author{Ali G.  Moghaddam}\email{Email: ali.moghaddam@aalto.fi}
\affiliation{Computational Physics Laboratory, Physics Unit, Faculty of Engineering and Natural Sciences, Tampere University, P.O. Box 692, FI-33014 Tampere, Finland}
\affiliation{Helsinki Institute of Physics P.O. Box 64, FI-00014, Finland}
\affiliation{Department of Applied Physics, Aalto University, 02150 Espoo, Finland}
 
\author{Teemu Ojanen}\email{Email: teemu.ojanen@tuni.fi}
\affiliation{Computational Physics Laboratory, Physics Unit, Faculty of Engineering and Natural Sciences, Tampere University, P.O. Box 692, FI-33014 Tampere, Finland}
\affiliation{Helsinki Institute of Physics P.O. Box 64, FI-00014, Finland}

\date{\today}

\begin{abstract}

Entanglement is a central diagnostic of quantum many-body states, but measuring it on quantum hardware is costly because it is a nonlinear function of the state. We introduce a fast quantum algorithm that extracts multiple
R\'enyi entanglement entropies $S_n$ from a single circuit, for states prepared by a known unitary $U$, the standard setting of digital quantum simulation. Applying the inverse $U^\dagger$ turns the moments $\mathrm{Tr}\,\rho_A^n$ into return probabilities, so that entropies are obtained by counting a single outcome rather than by averaging an observable. For odd $n$, the required number of shots scales as $e^{(n-1)S_n}$, independently of
the number of qubits $N$, and is quadratically smaller than in swap-test protocols; all lower odd orders come at no extra cost. For even $n$, the same run yields $S_n$ at shot cost comparable to the best available swap test, but additionally yields all odd
orders up to $2n-1$ without extra cost. This gives efficient and tomography-free access to properties of the entanglement spectrum, including its R\'enyi non-flatness, as a witness of non-local magic. A qubit-efficient variant runs on a fixed $2N$ qubits for any odd order, with an effective depth between reset and measurement of at most four times that of $U$. On a superconducting processor, we measure $S_2$ and $S_3$ of 30-qubit GHZ states across a symmetric bipartition and extract
the non-flatness in dual-unitary and Heisenberg XXZ brickwork dynamics, establishing the algorithm as practical on present-day hardware.
\end{abstract}

\maketitle

\section{Introduction}

Quantum computers make it possible to prepare and probe many-body states that are hard to access with classical methods \cite{altman2021,daley2022}. Among the properties of such states, entanglement plays a special role \cite{amico2008,horodecki2009}. It distinguishes quantum phases of matter, including topologically ordered ones \cite{kitaev2006,levin2006,li2008}, signals thermalization and information scrambling in many-body dynamics \cite{kaufman2016,abanin2019,hosur2016,nahum2017}, and sets the cost of classical simulation, for example with tensor networks \cite{eisert2010,schollwock2011,orus2014}. Measuring entanglement on quantum hardware is therefore a natural and important task. It is also a difficult one, because entanglement does not correspond to a standard physical observable as it is a nonlinear function of the quantum state \cite{ekert2002}.
\par
 
In typical quantum algorithms, from quantum simulation to variational quantum circuits and state-preparation routines, the state of interest is produced by a known circuit acting on a simple reference state, $|\psi\rangle = U|\mathbf{0}\rangle$ \cite{lloyd1996,peruzzo2014,cerezo2021,shende2006,plesch2011}. For a bipartition into subsystems $A$ and $B$, the entanglement is commonly characterized by the R\'enyi entropies
$S_n = \frac{1}{1-n}\ln \mathrm{Tr}\,\rho_A^n$ of the reduced density matrix $\rho_A$ \cite{horodecki2009,calabrese2004}. Estimating them requires access to the nonlinear functionals $\mathrm{Tr}\,\rho_A^n$.
Reconstructing $\rho_A$ by tomography requires a number of measurement repetitions that grows exponentially with the number of qubits in $A$ \cite{odonnell2016,haah2017}. Randomized-measurement protocols reduce this cost substantially, but it remains exponential in the subsystem size \cite{Elben2018,Brydges2019}. Swap-test approaches avoid this scaling: their cost is set by the entanglement itself rather than by the number of qubits
\cite{ekert2002}. 
In their general form, they prepare $n$ copies of the state and estimate $\mathrm{Tr}\,\rho_A^n$ as the expectation value of a cyclic permutation of the subsystems $A$ across the copies \cite{ekert2002,daley2012,islam2015}. This idea has been extended to the full entanglement spectrum \cite{johri2017}, and to ancilla-free circuits of constant depth for any $n$ \cite{subasi2019}. In all these protocols, however, the quantity of interest is obtained as an expectation value, estimated from the full measured bitstrings.
\par
 
 In this work, we introduce an efficient algorithm for R\'enyi entropies $n\geq2$ that exploits the fact that the preparation circuit $U$ is known \cite{Huhtanen2026}. As shown in Fig. \ref{fig:circuits}, by applying its inverse $U^\dagger$, we turn the problem into the estimation of a single probability, namely the return probability to the all-zero state. Compared to swap-test variants, this reduces the number of shots \emph{quadratically}, from $\sim e^{2(n-1)S_n}$ to $\sim e^{(n-1)S_n}$ for odd $n>1 $. Remarkably, our algorithm also provides all lower odd R\'enyi entropies without any additional cost. For even $n\geq 2$, the shot cost to access $S_{n}$ is the same as for the best available swap test, but one can additionally obtain every $S_{n'}$ for odd $n'$ with $1<n'\leq 2n-1$ without any extra cost. Thus, our algorithm enables fast \emph{entanglement spectroscopy} by efficient extraction of multiple R\'enyi entropies in a single execution run. Accessing multiple R\'enyi entropies of the state is important because it reveals features of the entanglement spectrum that are invisible to a single R\'enyi entropy, connecting directly to quantum chaos, information scrambling, random matrix theory, and unitary designs.  At the same time, the qubit count and circuit depth for our algorithm remain low, and in one variant of the algorithm both are even independent of the R\'enyi order $n$ for odd orders.  

Crucially, we complement these theoretical results with experiments on superconducting quantum hardware, which establish our entanglement spectroscopy algorithm as highly competitive in practice.
We evaluate $S_2$ and $S_3$ for a 30-qubit GHZ state under a symmetric bipartition, which, to our knowledge, constitutes the largest subsystem for which the third R\'enyi entropy has been measured on quantum hardware. We further track the evolution of the 
\emph{R\'enyi non-flatness} ($S_2-S_3$) in dual-unitary and Heisenberg-type (XXZ) brickwork circuits, which can probe the dynamics of non-local magic \cite{tarabunga2023,cao2024,karjula2026embezzlement}.

\section{Low-cost R\'enyi spectroscopy algorithm}

\begin{figure}
    \centering
    \includegraphics[width=0.99\linewidth]{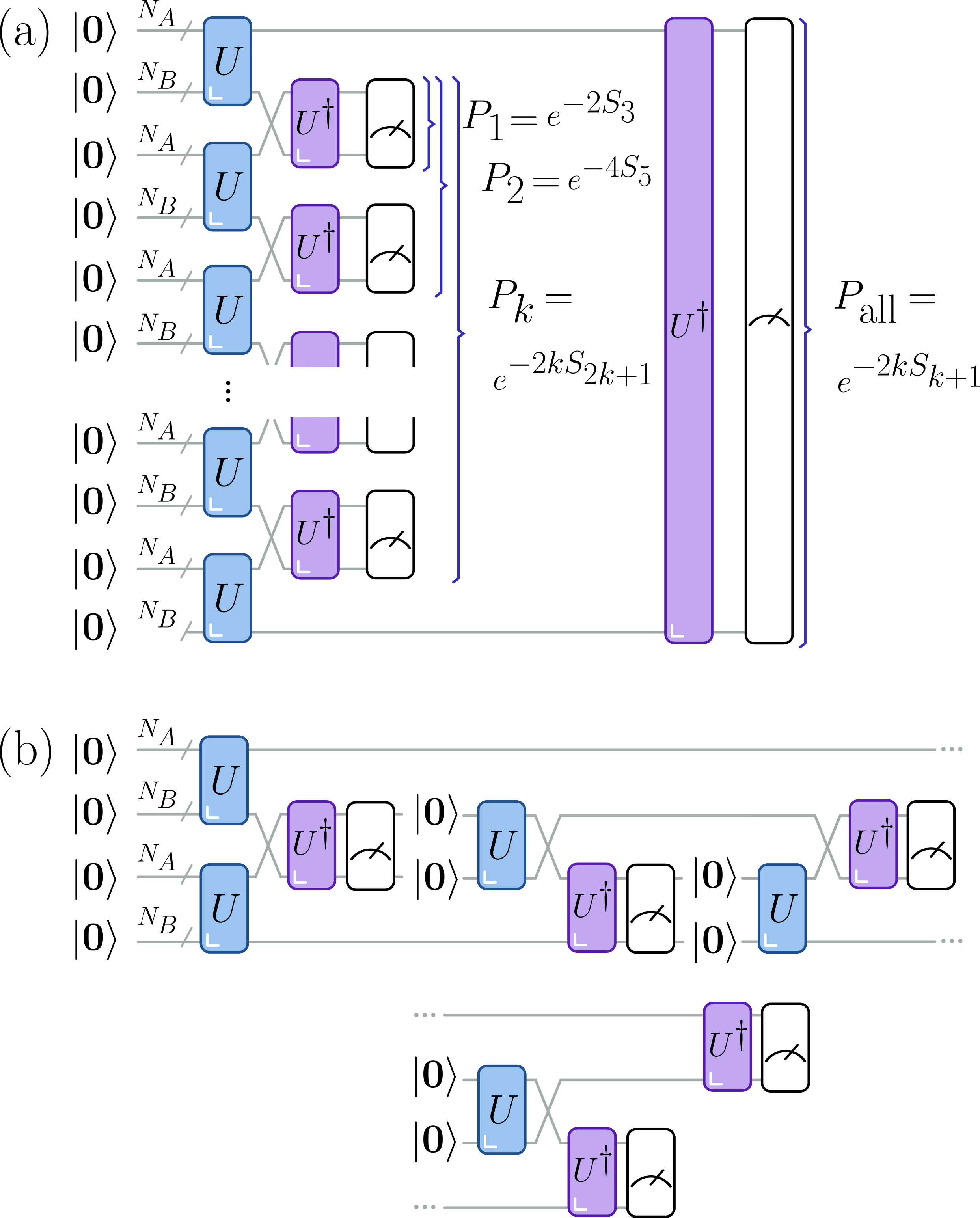}
    \caption{Quantum algorithm for fast, efficient entanglement spectroscopy. (a) The odd R\'enyi entropies $S_{2k+1}$ are sequentially encoded in the probability of obtaining the all-zero bitstring upon measuring nodes 1 to $k$. Each initial state $\ket{\bf 0}$ represents $N_A+N_B$ qubits (subsystems A and B, respectively), and all gates are $N_A+N_B$-qubit entangling gates. Obtaining $S_{2k+1}$ requires $k+1$ copies, and a circuit depth of $2d_{U}$. By closing the cycle with a final $(k+1)^{\rm th}$ $U^\dag$, one can also obtain $S_{k+1}$ from the probability $P_{\rm all}$ of all measurement outcomes being zero. (b) A qubit-efficient version that reduces the required qubit count to a fixed $2(N_A+N_B)$ by using mid-circuit measurements followed by resetting the measured qubits to $\ket{\bf 0}$. The effective circuit depth remains independent of $k$ and is only twice that of circuit (a), due to the measurement and reset procedure.}
    \label{fig:circuits}
\end{figure}

Assuming that the target state is generated by a known unitary $U$ as $\ket{\psi_{\rm tar}} = U\ket{\bf 0} $, we can write its Schmidt decomposition as
\begin{align}
\ket{\psi_{\rm tar}} = \sum_{i}\sqrt{\lambda_{i}}\ket{\lambda^A_{i}}\ket{\lambda^B_{i}},
\end{align}
where $\lambda_i$ are the eigenvalues of the reduced density matrix $\rho_A={\rm Tr}_B\ket{\psi_{\rm tar}}\bra{\psi_{\rm tar}}$, and $\{\ket{\lambda^A_{i}}\}$ and $\{\ket{\lambda^B_{i}}\}$ are orthonormal sets in subsystems $A$ and $B$.
To construct our first R\'enyi algorithm, we consider $k+1$ copies of the target state,
\begin{align}
   \ket{\Psi_{\rm tar}} = 
   \ket{\psi_{\rm tar}}^{\otimes (k+1)} 
    = \bigotimes_{q=1}^{k+1}   \sum_{i_q}\sqrt{\lambda_{i_q}}\ket{\lambda^A_{i_q}}_{q}
    \ket{\lambda^B_{i_q}}_{q},
\end{align}
where the subscript $q$ labels the copy.
Then, as shown in Fig.~\ref{fig:circuits}(a), we swap the $B$ subsystem of each copy with the $A$ subsystem of the next copy in a row, so that the $B$ part of copy $q$ and the $A$ part of copy $q+1$ form a new $N$-qubit register, and we apply $U^\dagger$ to each of these $k$ new registers \cite{Huhtanen2026}.
A crucial step is to notice that measuring these $k$ registers in the computational basis and postselecting on the all-zero outcome is equivalent to projecting them onto the state $U\ket{\bf 0}$. Postselecting all $k$ registers thus projects $\ket{\Psi_{\rm tar}}$ onto the state $\ket{\Psi_{M}}$ defined as
\begin{align}
   \ket{\Psi_{M}}= \bigotimes_{q=1}^{k}
    U \ket{{\bf 0}^A}_{q+1}\ket{{\bf 0}^B}_{q} 
    = \bigotimes_{q=1}^{k}   \sum_{j_q}\sqrt{\lambda_{j_q}}\ket{\lambda^A_{j_q}}_{q+1}
    \ket{\lambda^B_{j_q}}_{q}.
\end{align}

The projected state after measuring and postselecting on the all-zero outcome is given by $\left(\bra{\Psi_{M}} \otimes {\mathbbm 1}_{\rm rest}\right) \ket{\Psi_{\rm tar}}$, where the identity acts on the remaining subsystems $A_1$ and $B_{k+1}$, which are not measured. Each factor of $\bra{\Psi_{M}}$ overlaps the $B$ part of copy $q$ with the $A$ part of copy $q+1$, and orthonormality of the Schmidt vectors 
$
\braket{\lambda^B_{j_q} |\lambda^B_{i_q}} = \delta_{j_q i_q}, 
$ and 
$\braket{\lambda^A_{j_q}|\lambda^A_{i_{q+1}}} = \delta_{j_q i_{q+1}}$
forces all the indices to be equal, $i_1=j_1=i_2=\dots=j_k=i_{k+1}\equiv i$. Collecting the factors, the $k+1$ copies of the state contribute $\lambda_i^{(k+1)/2}$ and the $k$ projections contribute $\lambda_i^{k/2}$, so that
\begin{align}
   \left(\bra{\Psi_{M}} \otimes {\mathbbm 1}_{\rm rest}\right) \ket{\Psi_{\rm tar}} = 
   \sum_{i}\lambda_{i}^{k+1/2} \ket{\lambda^A_{i}}_{1}
    \ket{\lambda^B_{i}}_{k+1}.
\end{align}   
Its squared norm gives the postselection probability
\begin{align}
    P_{k} = \sum_{i}\lambda_{i}^{2k+1} = {\rm Tr}(\rho_A^{2k+1}) = e^{-2k S_{2k+1}},
\end{align}
so that the R\'enyi entropy of odd order $n=2k+1$ follows directly from a single probability, $S_{2k+1}=-\frac{1}{2k}\ln P_k$.

A key feature of our algorithm is that it expresses $M_n\equiv\mathrm{Tr}\,\rho_A^n$, for odd $n=2k+1$, as the probability of a single bitstring. In existing protocols, $M_n$ is instead estimated as the mean of a signed observable, whose relative fluctuations are much larger when $M_n$ is small. As a result, the number of shots required to estimate $S_n$ to a given precision scales as $e^{(n-1)S_n}$ in our algorithm, compared with $e^{2(n-1)S_n}$ for swap-test-based protocols as discussed in detail in Sec.~\ref{sec:discussion} and Appendix \ref{app:shots}. This quadratic reduction in sampling cost is the central advantage of the method and makes considerably more entangled states accessible to the spectroscopy method. Besides its low sampling cost, the algorithm is also efficient in circuit depth: each register undergoes $U$ followed by $U^\dagger$, so the depth is basically twice that of a suitably decomposed $U$, i.e.\ $2d_U$. This makes it ideal for shallow preparation circuits $U$.

We note that running the algorithm for $S_{2k+1}$ with a given $k$ also gives all the lower odd-order entropies $S_{2q+1}$ with $q< k$. This is because, while estimating the probability of all-zero outcomes in all $k$ registers (after the swap and the application of $U^\dag$), we also record the frequencies of all-zero outcomes in any smaller set of $q$ consecutive registers. Following the same argument as above, with the outcomes of the other registers summed over, this probability equals $P_q={\rm Tr}(\rho_A^{2q+1})$. The lower orders therefore come at no additional cost.

We can also close the cycle by applying a final, $(k+1)^{\rm th}$, $U^\dag$ and measuring the remaining register, formed by $B_{k+1}$ and $A_1$. 
The result is easy to check for the implementation in Fig.~\ref{fig:circuits}(a).
The probability of obtaining all zeros in this case is found by noting that the measurement now corresponds to a projection onto
\begin{align}
   \ket{\widetilde{\Psi}_{M}}= \bigotimes_{q=1}^{k+1}
    U \ket{{\bf 0}^A}_{q+1}\ket{{\bf 0}^B}_{q} 
    = \bigotimes_{q=1}^{k+1}   \sum_{j_q}\sqrt{\lambda_{j_q}}\ket{\lambda^A_{j_q}}_{q+1}
    \ket{\lambda^B_{j_q}}_{q},
\end{align}
where $q$ is treated as a cyclic variable modulo $k+1$, i.e.\ $k+2\equiv1$. Following the same argument as before, all indices are again forced to be equal, but now each of the $k+1$ copies and each of the $k+1$ projections contributes a factor $\lambda_i^{1/2}$, and no subsystem is left unmeasured. Hence,
the projection to this state reads
\begin{align}
\braket{\widetilde{\Psi}_{M}|\Psi_{\rm tar}} = 
   \sum_{i}\lambda_{i}^{k+1}
   = {\rm Tr}(\rho_A^{k+1}) = 
   e^{-k S_{k+1}},
\end{align}  
from which the corresponding probability becomes 
$P_{\mathrm{all}}=
\left[  {\rm Tr} (\rho_A^{k+1})\right]^2= e^{-2k S_{k+1}}$.
The closed cycle thus gives access to R\'enyi entropies of any integer order $n=k+1\geq 2$, including even orders. Since the probability is now the square of ${\rm Tr}(\rho_A^{n})$, the quadratic speed-up is lost, and the efficiency and cost become comparable to those of the modern variants of swap-test methods \cite{subasi2019,Yirka2021qubitefficient}. Despite the equal shot complexity for even orders $S_n$, our algorithm still has a crucial advantage over the swap tests, as it enables extraction of all the odd R\'enyi entropies $S_{n'}$ for $1<n'\leq 2n-1$ as discussed above.

\subsection{Qubit-efficient version} 

In the algorithm described above, the required number of copies, and thus the qubit count, grows linearly with the order of the R\'enyi entropy. We need $k+1$ copies or equivalently $N(k+1)$ qubits for entanglement spectroscopy up to $S_{2k+1}$. However, the qubit count can be made much more efficient by noticing that there is no need to use a new set of qubits for every copy: once a register has been measured, its qubits can be reset and reused again and again.
This trade-off is illustrated in Fig.~\ref{fig:circuits}(b), which shows a modified version of the algorithm where the qubit count is kept fixed at $2N\equiv2(N_A+N_B)$, independently of $k$. Also the effective depth, between initialization or reset and measurement, becomes at most $4 d_U$. Therefore, for higher R\'enyi orders, circuit of Fig.~\ref{fig:circuits}(b) provides a qubit-efficient method at the price of only a moderate increase in depth, by a factor of two. 

As in the original version, all lower-order R\'enyi entropies are obtained at no additional cost, and the final measurement closing the open cycle yields $S_{k+1}$. This is most easily seen by noting that the qubit-efficient algorithm is simply a reconfiguration of the same circuit. The qubits are shifted in space and time, while the order of gates and measurements remains unchanged. When the cycle is closed, however, the qubits in the uppermost subsystem $A$ are never reset and must therefore maintain their coherence until the final application of $U^\dagger$, over a depth of approximately $2k\,d_U$.

\section{R\'enyi entropies on superconducting hardware}
\label{sec:hardware}

We now demonstrate the algorithm on IBM's superconducting processor
\texttt{ibm\_aachen}~\cite{IBMQuantum} (see Appendix~\ref{app:hardware} for details). In all
experiments, we use the lowest-order version of the algorithm with a single node, $k=1$, which requires two copies of the target state. The probability of the all-zero outcome at the node gives $S_3$, while closing the cycle with the
return test gives $S_2$ from the same circuit. To compare the performance of our algorithm with the most competitive available entanglement-limited method, we also measure $S_2$ by Bell sampling~\cite{daley2012,islam2015,subasi2019},
in which the two copies are measured in the Bell basis and the purity is obtained from the parity of singlets in subsystem $A$. While our algorithm has clear theoretical advantages in the shot complexity, discussed before, running the two methods on present-day hardware involves many additional considerations, such as the processor connectivity, noise susceptibility and possibilities for error mitigation. As illustrated in this section, the  algorithm is not only competitive in theory but also in practice.

We consider three classes of target states of increasing complexity. GHZ states, whose
entanglement does not depend on system size, test how the algorithm scales to
large registers. A Clifford circuit with a single non-Clifford rotation tests
whether the algorithm can resolve the shape of the entanglement spectrum, and
not only its overall magnitude. Finally, brickwork circuits test the algorithm
in many-body dynamics, where both the entanglement and its spectrum evolve in
time.

\subsection{GHZ states: scaling with system size}
\label{sec:ghz}

\begin{figure}
    \centering
    \includegraphics[width=0.9\linewidth]{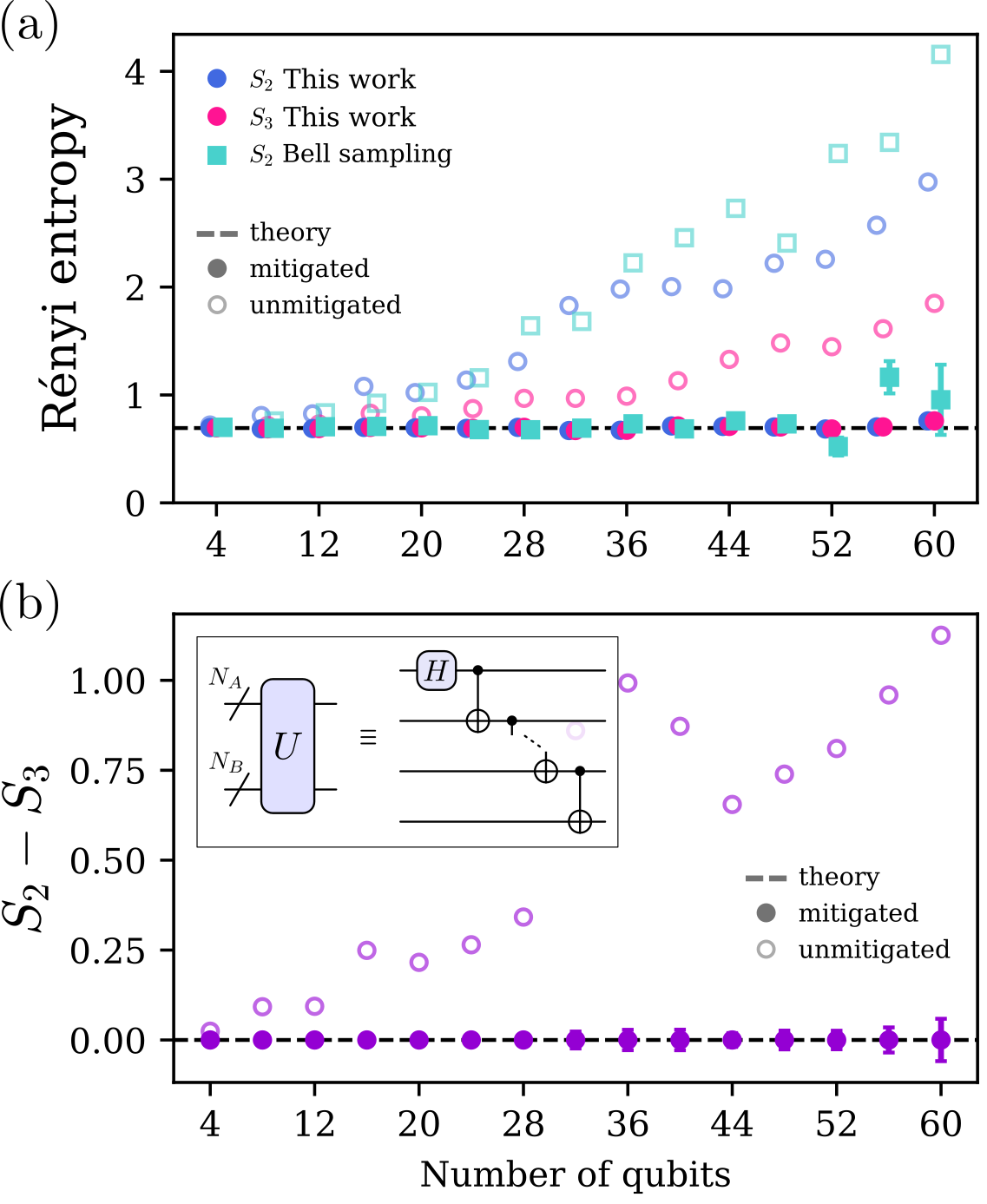}
    \caption{GHZ states on \texttt{ibm\_aachen} with up to $2(N_A+N_B)=60$ qubits per circuit. (a)  $S_2$ and $S_3$ from our algorithm and $S_2$ from Bell sampling. (b) R\'enyi non-flatness $S_2-S_3$, which vanishes with high precision after postselection for GHZ states.
    Preparation circuit $U$ (Hadamard and CNOT chain) 
    is shown in the inset of panel (b).
    }\label{fig:ghz}
\end{figure}

First, we consider measuring the entanglement of an $N$-qubit GHZ state across a symmetric bipartition with $N_A=N_B=N/2$. For any nontrivial bipartition, the GHZ state has two equal Schmidt coefficients, $\lambda_1=\lambda_2=1/2$, so all R\'enyi entropies take the same value, $S_n=\ln 2$, independent of $N$. This makes the GHZ state an ideal benchmark for the central feature of the  algorithm. Since the success probability $\mathrm{Tr}\rho_A^3=1/4$ is independent of system size, so is the ideal number of shots required to reach a given precision.

Figure \ref{fig:ghz}(a) shows $S_2$ and $S_3$ obtained with our algorithm for circuits of up to $2N=60$ qubits, together with $S_2$ obtained from Bell sampling. After error mitigation, the estimates from our algorithm agree with the exact
value $\ln 2$ to within $3.5\%$ for circuits of up to $2N=56$ qubits. At
$2N=60$, we obtain $S_2=S_3=0.76\pm0.03$, about $2.3\sigma$ above $\ln 2$,
where the small fraction of shots that pass postselection limits the
precision. The Bell-sampling estimates show larger deviations and become unreliable beyond $2N\approx 48$. Part of this advantage comes from the closed-loop layout, which is available because the GHZ state is symmetric under permutations of its qubits and removes all SWAP gates from our algorithm (Appendix~\ref{app:compilation}).

We note that the GHZ state admits a range of powerful error-mitigation techniques, including parity checks, which are detailed in Appendix \ref{app:hardware}. Because the GHZ state is a \emph{stabilizer state}, its ideal output satisfies many exact parity constraints, which allow us to detect errors that remain after standard mitigation. As a result, our algorithm recovers the exact value of the entropy with very high precision for systems of up to $2N = 56$ qubits. Some of these mitigation steps, however, rely on postselection, whose sampling overhead grows with system size (see Appendix~\ref{app:compilation}). This overhead is the main reason we did not go beyond $2N=60$ qubits.

\subsection{Witnessing non-stabilizerness}
\label{sec:magic}
 
Beyond the amount of entanglement, the algorithm gives access to the shape of the entanglement spectrum through the comparison of different R\'enyi entropies. Stabilizer states have flat entanglement spectra, so all their R\'enyi entropies coincide \cite{Fattal2004,Plenio2005,Winter2013}. For a pure state, a nonzero R\'enyi non-flatness $S_2-S_3$ therefore certifies that the state cannot be mapped to a stabilizer state by local unitaries on $A$ and $B$, i.e., that it carries non-local magic. The R\'enyi non-flatness is closely related to the antiflatness of the spectrum, $\mathcal{F}=\mathrm{Tr}\rho_A^3-(\mathrm{Tr}\rho_A^2)^2$, which was proposed as a probe of non-stabilizerness in Ref.~\cite{tarabunga2023}, through $S_2-S_3=\tfrac{1}{2}\ln\!\big[1+\mathcal{F}/(\mathrm{Tr}\rho_A^2)^2\big]$. Since both terms of $\mathcal{F}$ follow from the node and return probabilities of the algorithm, the antiflatness is likewise obtained from a single circuit, without tomography. Note that a vanishing R\'enyi non-flatness does not exclude magic altogether, since magic that is local to $A$ or $B$ leaves the spectrum unchanged. The R\'enyi non-flatness is thus a witness of non-local magic rather than a measure of the total magic.

\begin{figure}
    \centering
    \includegraphics[width=0.8\linewidth]{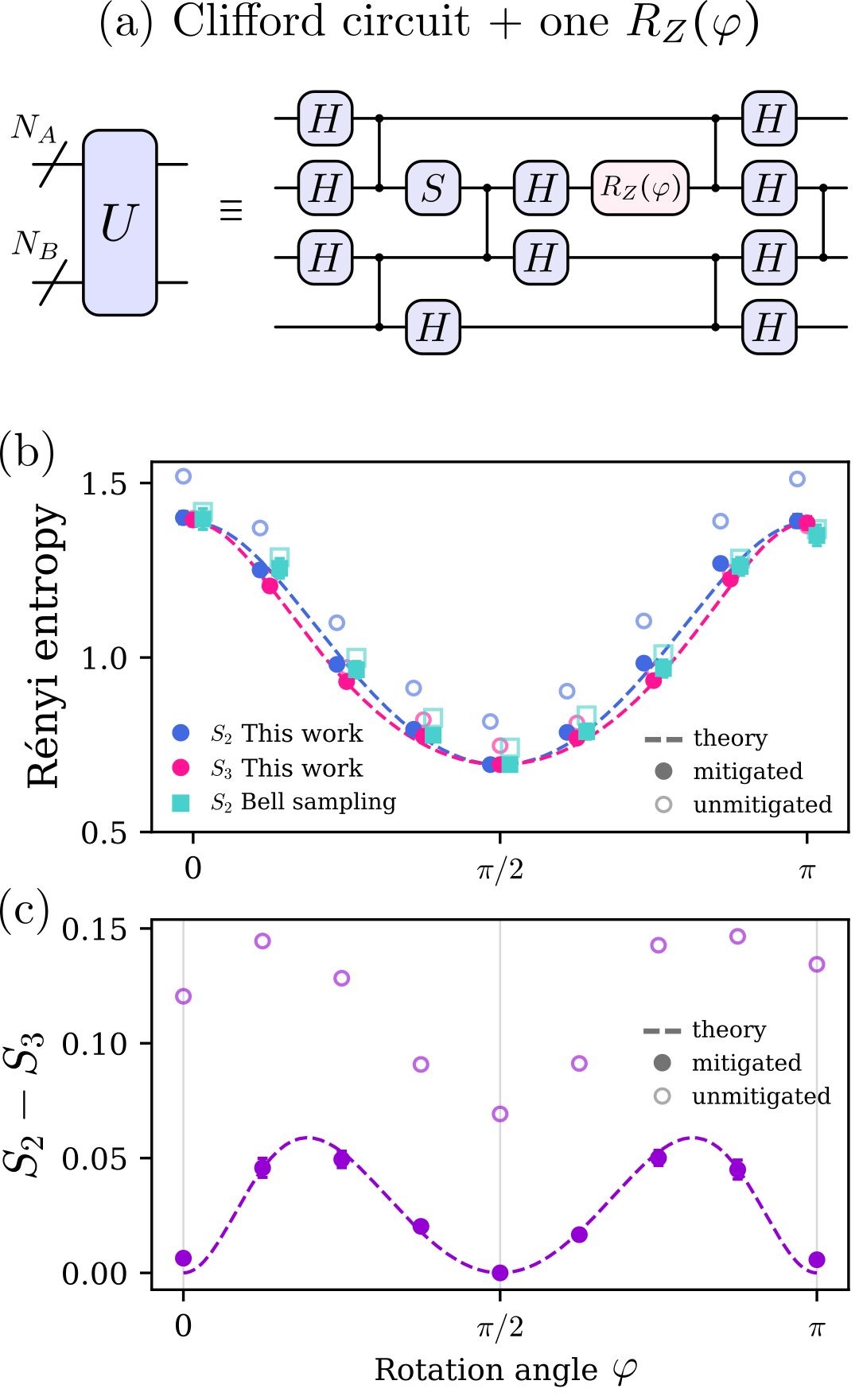}
    \caption{Witnessing non-stabilizerness on \texttt{ibm\_aachen}. (a) Four-qubit Clifford circuit $U$ with
a single non-Clifford rotation $R_Z(\varphi)$; $N_A=N_B=2$. (b) $S_2$ and $S_3$ from our algorithm
and $S_2$ from Bell sampling versus $\varphi$. (c) R\'enyi non-flatness $S_2-S_3$.}
    \label{fig:magic}
\end{figure}

To test this capability, we consider a four-qubit Clifford circuit with $N_A=N_B=2$, into which we insert a single rotation $R_Z(\varphi)$ with the preparation unitary shown in Fig.~\ref{fig:magic}(a). The circuit is Clifford for $\varphi=0,\pi/2,\pi$, where the R\'enyi non-flatness must vanish, and generates non-local magic at intermediate angles. Figure~\ref{fig:magic}(b) shows that $S_2$ and $S_3$ obtained with the algorithm, as well as $S_2$ from Bell sampling, follow the exact values as a function of $\varphi$. As shown in Fig.~\ref{fig:magic}(c), the measured R\'enyi non-flatness vanishes at the Clifford angles up to a small residual offset that is nearly independent of $\varphi$, consistent with the state-independent shift expected from noise (see Appendix~\ref{app:noise}). After error mitigation, the R\'enyi non-flatness closely follows the exact prediction.

\subsection{Entanglement dynamics in quantum circuits}
\label{sec:brickwork}

Finally, we study the growth of entanglement from the N\'eel state $|0101\cdots\rangle$ under two brickwork circuits, in which each layer consists of two-qubit gates acting first on the even and then on the odd bonds of the chain. We denote the number of layers by $L$. Details of the error mitigation applied to the hardware data are given in Appendix~\ref{app:hardware}.

\begin{figure*}
    \centering
    \includegraphics[width=\linewidth]{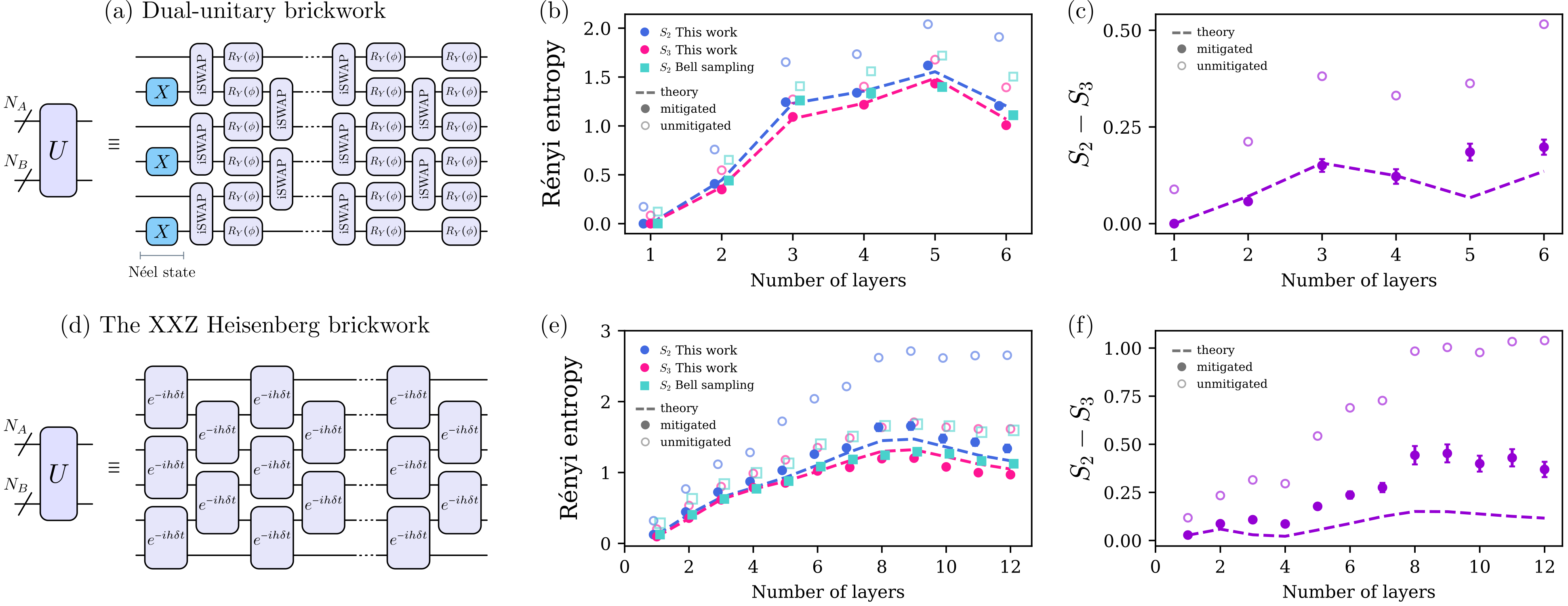}
    \caption{Entanglement dynamics of brickwork circuits on \texttt{ibm\_aachen},
starting from the N\'eel product state. 
(a) Dual-unitary circuit composed of iSWAP gates and single-qubit rotations $R_Y(\phi)$ with $\phi=\pi/4$.
(b) $S_2$ and $S_3$ obtained with our algorithm, and $S_2$ obtained from Bell sampling, versus the number of layers $L$, with and without error mitigation. Dashed lines show the exact values.
(c) R\'enyi non-flatness $S_2-S_3$ versus $L$.
(d) Trotterized XXZ Heisenberg chain, using two-qubit gates $e^{-ih\,\delta t}$ with the time step $\delta t=0.125$.
(e,f) Same as (b,c) for the XXZ circuit.
}
    \label{fig:brickwork}
\end{figure*}

The first circuit is a dual-unitary brickwork circuit schematically shown in Fig.~\ref{fig:brickwork}(a), in which each layer consists of iSWAP gates on alternating bonds followed by single-qubit rotations $R_Y(\phi)$ on all qubits. Dual-unitary circuits remain unitary under the exchange of space and time and constitute exactly solvable models of many-body quantum chaos, in which entanglement spreads at the maximal velocity~\cite{Bertini2019,Bertini2019PRX}. We consider $N=6$ qubits with $N_A=N_B=3$ and $\phi=\pi/4$, noting that $\phi=0,\pi/2,\pi$ correspond to Clifford circuits. As shown in Fig.~\ref{fig:brickwork}(b), the measured $S_2$ and $S_3$ agree well with the exact entanglement growth. The R\'enyi non-flatness depicted in Fig.~\ref{fig:brickwork}(c) is in close agreement with the exact values up to $L=4$, while at $L\ge5$ it is overestimated, as the circuit depth becomes sufficient for residual noise to distort the spectrum. For deeper circuits, the ideal output lacks the structure required to identify and discard erroneous shots, so that error mitigation relies solely on a calibration of the overall noise level (see Appendix~\ref{app:hardware}).

The second circuit, shown schematically in Fig.~\ref{fig:brickwork}(d), implements a Trotterized evolution of the XXZ Heisenberg chain with the time step $\delta t=0.125$, using two-qubit gates $e^{-ih\,\delta t}$, generated by the bond Hamiltonian $h=J(XX+YY+\Delta\,ZZ)$ with coupling $J=1$, anisotropy $\Delta=0.5$. We consider $N=6$ qubits and up to $L=12$ layers. Since the dynamics conserves the number of excitations, shots violating this conservation law can be discarded at all depths (see Appendix~\ref{app:hardware}). The measured entropies for the spin chain are plotted in Fig.~\ref{fig:brickwork}(e). 
They agree approximately with the exact values for up to about seven layers. Over the same range,
the R\'enyi  non-flatness closely follows the exact prediction. Its growth signals the development of
a non-flat entanglement spectrum and, consequently, the generation of non-local
magic~\cite{tarabunga2023,karjula2026embezzlement} [see Fig.~\ref{fig:brickwork}(f) for details]. 

At larger depths, the measured non-flatness exceeds the exact value, with $S_2$ drifting above and $S_3$ below their respective exact curves. This deviation is a systematic effect of noise rather than a physical feature. The return test involves an additional $U^\dagger$ and a larger number of measured qubits, causing the noisy success probability of $S_2$ to be suppressed by a smaller factor, $f_{\rm all}<f_{1}$. According to Eq.~\eqref{eq:shift}, this introduces a positive bias of $\tfrac12\ln(f_{1}/f_{\rm all})$ in $S_2-S_3$, which increases with circuit depth. The single-circuit Clifford calibration only partially compensates for this bias, while errors that conserve the number of excitations remain undetected by postselection. We therefore restrict our interpretation of the non-flatness to $L\lesssim7$. By contrast, Bell sampling yields values of $S_2$ that more closely follow the exact prediction, owing to the smaller number of two-qubit gates in its compiled circuit, as illustrated in Appendix~\ref{app:compilation}. However, it does not provide access to $S_3$ or, consequently, to the non-flatness.

\section{Contrasting entanglement spectroscopy with other methods}\label{sec:discussion}

Our entanglement spectroscopy algorithm is designed for the typical setting in digital quantum simulation, where the state of interest $\ket{\psi_{\rm tar}} = U\ket{\bf 0}$ is generated on the processor by a known unitary. In this context, the cost of state preparation must be included in the resource accounting for every method: a copy-based swap or cyclic-permutation test, which are the relevant competitors to our algorithm, also apply $U$ to prepare each input copy. The relevant comparison is therefore not whether a method uses $U$, but how many simulation blocks it requires per circuit execution, how many executions it requires to estimate the desired moment, and what additional gates and coherence it demands. For practical use, the processor connectivity and error mitigation techniques become also relevant in the comparison. Here we contrast both theoretical and practical aspects of our algorithm to other available methods.

\subsection{Theoretical considerations}

The theoretical advantage of our algorithm rests on three features. (a) Each R\'enyi moment is obtained as the probability of a single bitstring rather than as an expectation value, which depends on all measured bits. (b) The circuit designed for $S_{2k+1}$ yields all lower odd-order R\'enyi entropies at no additional cost. (c) The reduced shot count does not come at the price of substantially more qubits or deeper circuits. We discuss these points in turn.

\emph{(a) Single bitstring probability instead of an expectation value.}
The indicator of the all-zero outcome, which takes the value $1$ if this outcome occurs and $0$ otherwise, is a Bernoulli variable with mean $M_n=e^{-(n-1)S_n}$. Its relative variance, $(1-M_n)/M_n$, therefore grows only as $M_n^{-1}$ for small $M_n$. Swap-test and cyclic-permutation protocols~\cite{ekert2002,daley2012,islam2015,subasi2019,Yirka2021qubitefficient} instead average a $\pm1$ variable with variance of order one, whose relative variance grows as $M_n^{-2}$. Since a relative error $\epsilon$ on $M_n$ corresponds to an absolute error $\epsilon/(n-1)$ on $S_n$, the two approaches require (see Appendix~\ref{app:shots})
\begin{equation}
  N_{\rm sh}^{\rm post}\sim\frac{e^{(n-1)S_n}}{\epsilon^2},\qquad
  N_{\rm sh}^{\rm swap}\sim\frac{e^{2(n-1)S_n}}{\epsilon^2},
  \label{eq:shotcompare}
\end{equation}
up to logarithmic confidence factors and constants of order one. The reduction is thus quadratic in the entanglement-dependent factor that dominates the cost, which makes considerably more entangled states accessible.

\emph{(b) Entanglement spectroscopy from one circuit.}
A single run yields more than one entropy. The circuit for order $2k+1$ also gives all lower odd orders $S_3,\dots,S_{2k-1}$ from the frequencies of zeros on subsets of the registers, while the final measurement closing the chain gives $S_{k+1}$, which is of even order for odd $k$. The quadratic reduction in shot cost applies to the odd orders, whereas $S_{k+1}$ is obtained with the same shot scaling as in swap-test protocols. Several moments of the spectrum are thus obtained from the same shots, without tomography or randomized measurements. The simplest case, $k=1$, already has a direct physical application. The node probability gives $\mathrm{Tr}\,\rho_A^3$ and its joint probability with the return test gives $(\mathrm{Tr}\,\rho_A^2)^2$. Their difference is the antiflatness of the spectrum, a witness of non-local magic~\cite{tarabunga2023}.

\emph{(c) Efficient in quantum resources per shot.}
The smaller shot count does not come at the expense of larger per-shot resources. For $n=2k+1$, the open-chain circuit of Fig.~\ref{fig:circuits}(a) uses $k+1$ applications of $U$ and $k$ of $U^\dagger$, i.e., $n$ simulation blocks, the same number as the $n$ state preparations of an $n$-copy permutation test. If $U^\dagger$ costs about as much as $U$, the total simulation cost, i.e., blocks per shot times the number of shots, is therefore reduced by the full factor $e^{(n-1)S_n}$. The circuit requires $(k+1)N$ qubits instead of the $nN$ of the $n$-copy test, i.e., close to half as many for large $n$. The reset-based variant of Fig.~\ref{fig:circuits}(b) runs on a fixed $2N$ qubits for any odd order, and since each qubit is reset to a fresh state after a depth of at most $4d_U$ layers, the effective depth between resets, which sets the decoherence each qubit accumulates, remains bounded by $4d_U$ independently of $n$. This holds for the open chain, and the bound counts unitary gate layers and does not include the time of the mid-circuit measurements and resets. Neither version requires ancillas, controlled swaps, or controlled permutations. The only operations are the simulation circuit, its inverse, and measurements in the computational basis, all of which a digital quantum simulator provides natively.

\emph{Scope and limitations.}
The advantage expressed by Eq.~\eqref{eq:shotcompare} assumes that the preparation circuit $U$ is known and that $U^\dagger$ can be implemented at comparable cost. This holds in typical digital quantum simulation, but not for states supplied by an unknown source. For such states, tomography and randomized-measurement schemes are applicable, but their cost grows exponentially with the number of subsystem qubits $N_A$. These methods are therefore restricted to moderate subsystem sizes and are complementary to our algorithm, whose cost is limited only by the entanglement. For the 30-qubit GHZ state of Fig.~\ref{fig:ghz}, for instance, our algorithm requires a number of shots independent of system size, whereas randomized-measurement schemes require a number of measurements scaling as $2^{bN_A}$, with $b$ of order one~\cite{Elben2018,Brydges2019}, which for $N_A=15$ becomes prohibitive. Quantum algorithms assuming purified query access to $U$ and $U^\dagger$ have also been proposed for R\'enyi entropies~\cite{Subramanian2021,Wang2024}. They rely on quantum singular value transformation or block encodings of the density matrix, with a cost set by the dimension, rank, or smallest eigenvalue of $\rho_A$ rather than by its entanglement. Echo-type protocols based on forward--backward evolution~\cite{Zhou2026echo} likewise require resources that grow exponentially with the number of qubits. To our knowledge, none of these approaches provides an entanglement-limited, ancilla-free circuit that yields several R\'enyi orders and runs on present-day hardware.

\subsection{Practical considerations}

Beyond its theoretical advantages, the algorithm has three practical features that make it well suited to present-day quantum hardware, concerning its response to noise, its performance on current devices, and its compatibility with limited qubit connectivity.

\emph{Error detection and noise structure.}
Because the estimator is the probability of a single bitstring at the end of a forward--backward circuit, the algorithm responds to noise in a particularly simple way. A typical error scatters the output away from the all-zero string, to which it returns by chance only with a probability exponentially small in the number of measured qubits. To leading order, noise therefore suppresses the signal by a factor $f$, $P\to fP$, and shifts each entropy by $-\ln f/[c(n-1)]$, with $c = 1$ for the open chain and $c = 2$ for the closed cycle, independently of the target state (Appendix~\ref{app:noise}). This is why a calibration with a reference circuit of the same structure suffices, and why the unmitigated R\'enyi non-flatness in Fig.~\ref{fig:magic}(c) shows a nearly constant offset. Whenever the target state has additional structure, such as stabilizer parities or conserved charges, the algorithm can be combined with the corresponding postselection, as in the GHZ and XXZ examples.

\emph{Performance on present hardware.}
Owing to its minimal hardware requirements [point (c) above], the algorithm allowed us to measure $S_2$ and $S_3$ across a symmetric cut of a 30-qubit GHZ state and to resolve the entanglement dynamics of two brickwork circuits on current superconducting hardware. In practice, the reachable circuit depth is limited by residual noise, which distorts the spectrum beyond a few brickwork layers, while the postselection overhead, where applicable, grows with system size.

\emph{Connectivity and compilation.}
Standard complexity estimates count gates but not their spatial range. On locally connected superconducting processors, however, long-range two-qubit gates must be compiled into SWAP chains, which add depth and errors. Conventional multi-copy protocols are particularly affected. Bell sampling requires transversal gates between corresponding qubits of the two copies, which on a planar layout generally conflicts with the connectivity needed to prepare each copy, and ancilla-based swap tests require a single ancilla to control swaps on all qubit pairs. In our scheme, the copies are coupled only through the simulation circuit and its inverse. For the permutation-symmetric GHZ state, this structure enables the closed-loop layout of Appendix~\ref{app:compilation}, which requires no SWAP gates and gives about three times fewer two-qubit gates than Bell sampling at 60 qubits. For generic brickwork circuits, however, the gates in $U^\dagger$ that cross the cut must still be routed. Consequently, the additional $U^\dagger$ blocks cause the compiled gate count of our algorithm to grow approximately twice as fast with circuit depth as that of Bell sampling (Appendix~\ref{app:compilation}).

\section{Summary}
We introduced fast entanglement spectroscopy for the standard setting of digital quantum simulation, where the target state is prepared by a known circuit $U$. By applying $U^\dagger$, our algorithm turns the measurement of R\'enyi entropies from an expectation-value problem into a counting problem. This reduces the shot cost of odd-order entropies quadratically compared to swap-test-based protocols, to $e^{(n-1)S_n}$, which in the noiseless limit is set by the entanglement rather than by the number of qubits. A single run also yields all lower odd orders at no extra cost. For even orders the quadratic speed-up is absent, but at the cost of a single $S_n$, the algorithm additionally delivers all odd orders up to $2n-1$. No ancillas or controlled permutations are needed, and a qubit-efficient variant runs on a fixed $2N$ qubits for any odd order. 
On superconducting hardware, we measured $S_2$ and $S_3$ for GHZ states in circuits of up to 60 qubits, with subsystem sizes of up to 15 qubits. To the best of our knowledge, this is the largest subsystem size for which the third Rényi entropy has been measured on quantum hardware do far. We also tracked the R\'enyi non-flatness of the entanglement spectrum, a witness of non-local magic, in dual-unitary and Trotterized dynamics of an XXZ spin chain. Since errors rarely return the circuit to the all-zero outcome, noise acts as a nearly state-independent rescaling, and the algorithm combines naturally with error detection and mitigation. Entanglement spectroscopy thus becomes a practical diagnostic for quantum simulation and quantum dynamics on present-day processors.

\subsection*{Data Availability}
The source code, simulation parameters and experimental results generated and/or analyzed during the current study are available in the GitHub repository \cite{MyCode2026}.

\acknowledgements
This work was supported by the Finnish Research Council project 362573 and the Finnish quantum flagship program. This work is part of the Finnish Center of Excellence in Quantum Materials (QMAT). We acknowledge the use of IBM Quantum Credits for this work. The views expressed are those of the authors, and do not reflect the official  policy or position of IBM or the IBM Quantum team.
 
\appendix
\section{Shot complexity of the entropy algorithm}
\label{app:shots}
 
In each shot, the algorithm either succeeds (all measured qubits are $0$) or fails. Let $X_a\in\{0,1\}$ denote the outcome of shot $a$, with $\Pr(X_a=1)=p$ and $\Pr(X_a=0)=1-p$. For $N_{\rm sh}$ independent shots, define $X=\sum_{a=1}^{N_{\rm sh}}X_a$ and $\hat p=X/N_{\rm sh}$. Then $X$ is binomial with mean $\mu=N_{\rm sh}p$. We bound the probability of a relative error for $0<\epsilon<1$.
 
For the upper tail, Markov's inequality and the moment-generating function give, for $t>0$,
\begin{align}
 \Pr\big(X\geq(1+\epsilon)\mu\big)
 &\leq e^{-t(1+\epsilon)\mu}\,\mathbb{E}[e^{tX}]\\
 &=e^{-t(1+\epsilon)\mu}(1-p+pe^t)^{N_{\rm sh}}\\
 &\leq\exp\!\left[\mu(e^t-1)-t(1+\epsilon)\mu\right],
\end{align}
where $1+y\leq e^y$ is used in the last step. Minimizing at $t=\ln(1+\epsilon)$ yields
\begin{equation}
 \Pr\big(X\geq(1+\epsilon)\mu\big)
 \leq\exp\!\left[-\mu\left((1+\epsilon)\ln(1+\epsilon)-\epsilon\right)\right].
\end{equation}
 
For the lower tail, apply Markov's inequality to $e^{-sX}$, with $s>0$:
\begin{align}
 \Pr\big(X\leq(1-\epsilon)\mu\big)
 &\leq e^{s(1-\epsilon)\mu}\,\mathbb{E}[e^{-sX}]\\
 &=e^{s(1-\epsilon)\mu}(1-p+pe^{-s})^{N_{\rm sh}}\\
 &\leq\exp\!\left[\mu(e^{-s}-1)+s(1-\epsilon)\mu\right].
\end{align}
Choosing $s=-\ln(1-\epsilon)$ gives
\begin{equation}
 \Pr\big(X\leq(1-\epsilon)\mu\big)
 \leq\exp\!\left[-\mu\left(\epsilon+(1-\epsilon)\ln(1-\epsilon)\right)\right].
\end{equation}
For $0<\epsilon<1$, the two rate functions obey $(1+\epsilon)\ln(1+\epsilon)-\epsilon\geq\epsilon^2/3$ and $\epsilon+(1-\epsilon)\ln(1-\epsilon)\geq\epsilon^2/2$. A union bound therefore gives
\begin{equation}
 \Pr\big(|\hat p-p|\geq\epsilon p\big)
 \leq 2\exp\!\left(-\frac{N_{\rm sh}p\epsilon^2}{3}\right).
\end{equation}
Thus, for confidence at least $1-\delta$, it suffices to take
\begin{equation}\label{eq:bound}
 N_{\rm sh}\geq\frac{3}{p\epsilon^2}\ln\!\left(\frac{2}{\delta}\right).
\end{equation}
Since the postselection probability for an odd-order R\'enyi entropy circuit is $p=e^{-(n-1)S_n}$, the shot requirement scales as $e^{(n-1)S_n}\epsilon^{-2}\ln(2/\delta)$.

The bound \eqref{eq:bound} controls the tails of the binomial distribution, and its $1/(p\epsilon^2)$ scaling also follows directly from the variance $\mathrm{Var}(\hat p)=p(1-p)/N_{\rm sh}$. Since $p=e^{-(n-1)S_n}$, the natural estimator of the entropy is $\hat S_n=-\ln\hat p/(n-1)$. Propagating the variance of $\hat p$ to linear order gives
\begin{align}
\mathrm{Var}(\hat S_n) \approx \frac{1}{(n-1)^2}\frac{\mathrm{Var}(\hat p)}{p^2}
=\frac{1}{(n-1)^2}\,\frac{1-p}{p\,N_{\rm sh}},
  \label{eq:sigmaS_0}
\end{align}
so that the statistical error of the entropy estimate is
\begin{equation}
  \sigma_{S_n}\simeq\frac{1}{n-1}\sqrt{\frac{e^{(n-1)S_n}-1}{N_{\rm sh}}}
  \approx\frac{e^{(n-1)S_n/2}}{(n-1)\sqrt{N_{\rm sh}}},
  \label{eq:sigmaS}
\end{equation}
where the last approximation holds for
$e^{(n-1)S_n}\gg 1$.
This reproduces the scaling of Eq.~\eqref{eq:bound}, with the relative error $\epsilon=(n-1)\sigma_{S_n}$ on $p$.
 
Swap-test methods instead obtain $M_n=\mathrm{Tr}\,\rho_A^n$ as the mean of a $\pm1$ variable $X^{\rm swap}$. Its variance, $\mathrm{Var}(X^{\rm swap})=1-M_n^2$, remains close to one, since the mean $\mathbb{E}(X^{\rm swap})=M_n$ is small. For $S_2$, this is Bell sampling of two copies~\cite{daley2012,islam2015,GarciaEscartin2013}, and for $S_3$ the cyclic-permutation test on three copies~\cite{subasi2019}. The same error propagation then gives
\begin{equation}
  \sigma^{\rm swap}_{S_n}
  \approx
  \frac{1}{n-1}\frac{\sqrt{\mathrm{Var}(X^{\rm swap})/N_{\rm sh}}}{\mathbb{E}(X^{\rm swap})}
  \approx\frac{e^{(n-1)S_n}}{(n-1)\sqrt{N_{\rm sh}}},
  \label{eq:sigmaSwap}
\end{equation}
up to a constant of order one that depends on the specific estimator.
Comparing Eqs.~\eqref{eq:sigmaS} and \eqref{eq:sigmaSwap}, the error of the
algorithm is smaller by a factor of about $e^{(n-1)S_n/2}$, so that it
requires about $e^{(n-1)S_n}$ times fewer shots for the same precision. For
$S_3$, the algorithm needs a number of shots scaling as $e^{2S_3}$, compared
with $e^{4S_3}$ for the three-copy test, which is the quadratic reduction
discussed in Sec.~\ref{sec:discussion}. The advantage is specific to odd orders: $S_2$ is
obtained from the closed cycle, whose success probability
$(\mathrm{Tr}\rho_A^2)^2=e^{-2S_2}$ gives
$\sigma_{S_2}\simeq\sqrt{e^{2S_2}-1}/(2\sqrt{N_{\rm sh}})$. This has the same
scaling as Bell sampling, and only the prefactor is smaller by two,
corresponding to four times fewer shots.

\begin{figure}[t]
    \centering
    \includegraphics[width=0.9\linewidth]{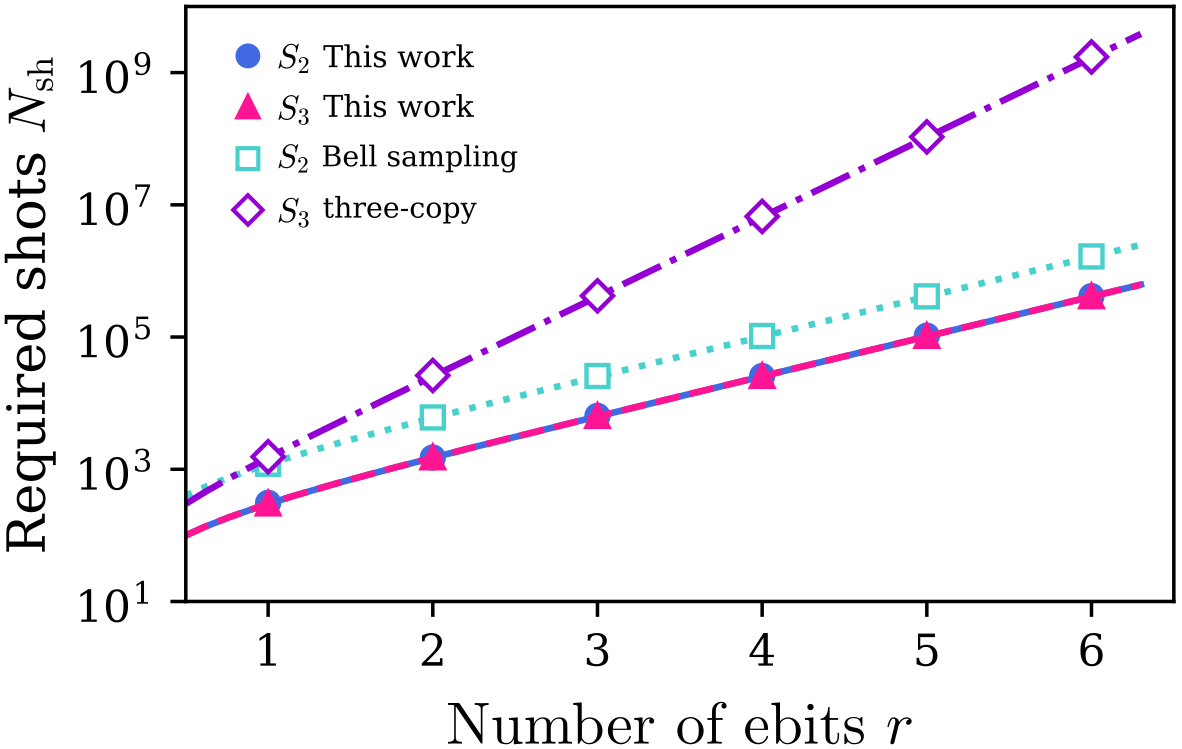}
\caption{Number of shots $N_\mathrm{sh}$ needed to estimate the entropy with statistical error
$\sigma_S = 0.05$ for random stabilizer states of Schmidt rank $2^r$ and a flat spectrum, $S_2 = S_3 = r\ln 2$, without noise. Symbols are obtained by binomial resampling of the ideal outcome distributions, and lines
are Eqs.~\eqref{eq:sigmaS} and \eqref{eq:sigmaSwap}. The x-axis is the number of ebits $r$, at $N = 16$ qubits. $N_\mathrm{sh}$ grows as $e^{2S}$ for the algorithm and as
$e^{4S}$ for the three-copy test, and Bell sampling needs four times more shots than the algorithm for
$S_2$. The algorithm curves for $S_2$ and $S_3$ coincide.}    
    \label{fig:stat_error}
\end{figure}

Figure~\ref{fig:stat_error} illustrates these scalings for random stabilizer states with $r$ ebits across the cut (Schmidt rank $2^r$), whose entanglement spectrum is flat, so that $S_2=S_3=r\ln2$. It shows the number of shots required to reach a
statistical error $\sigma_S=0.05$, obtained by resampling the ideal outcome
distributions and from Eqs.~\eqref{eq:sigmaS} and
\eqref{eq:sigmaSwap}. On the logarithmic scale, the curves for $S_3$
grow with slopes $2$ for the algorithm and $4$ for the three-copy test, so that
the gap between them widens exponentially with entanglement. For $r=3$, the
algorithm requires about $6\times10^3$ shots, compared with about $4\times10^5$
for the three-copy test. For $S_2$, the curves of the algorithm and of Bell
sampling are parallel and separated by a constant factor of four. Since the
spectrum is flat, $(\mathrm{Tr}\rho_A^2)^2=\mathrm{Tr}\rho_A^3$, and the
algorithm curves for $S_2$ and $S_3$ coincide. The effect of noise on these estimates is discussed in
Appendix~\ref{app:noise}.

\section{Effects of noise}
\label{app:noise}

We consider stochastic errors, in which each gate or measurement is followed by a random error with a small probability. Let $f$ denote the probability that no error affecting the outcome occurs during a run of the circuit. The measured probability of the all-zero outcome is then
\begin{equation}
  \tilde P = f\,P + (1-f)\,P_{\rm err},
  \label{eq:noisyP}
\end{equation}
where $P=e^{-c(n-1)S_n}$ is the ideal value, with $c=1$ for the open chain and $c=2$ for the closed cycle, and $P_{\rm err}$ is the probability of still obtaining $0\cdots0$ after an error has occurred.

The key property of the algorithm is that $P_{\rm err}$ is typically small.
In the absence of errors, each measured register returns to the all-zero
string with probability $P$, and the remaining weight is spread over the
other bit strings allowed by the ideal output distribution, which is sparse
for structured states. An error occurring between $U$ and $U^\dagger$ is propagated by the inverse circuit and, in a scrambling circuit, generally
moves the outcome onto unrelated bit strings, so that $P_{\rm err}$ is of
order $2^{-m}$, where $m$ is the number of measured qubits. The same
mechanism underlies the Loschmidt echo, whose return probability is a
standard measure of how perturbations spread in many-body
dynamics~\cite{Peres1984,Gorin2006}, as well as mirror circuits, in which the
return probability of $U^\dagger U$ decays with the overall circuit fidelity
and is used to benchmark quantum processors~\cite{Proctor2022}. When
$fP\gg(1-f)P_{\rm err}$, noise therefore only rescales the signal,
$P\to fP$.

\begin{figure}[t]
    \centering
    \includegraphics[width=\linewidth]{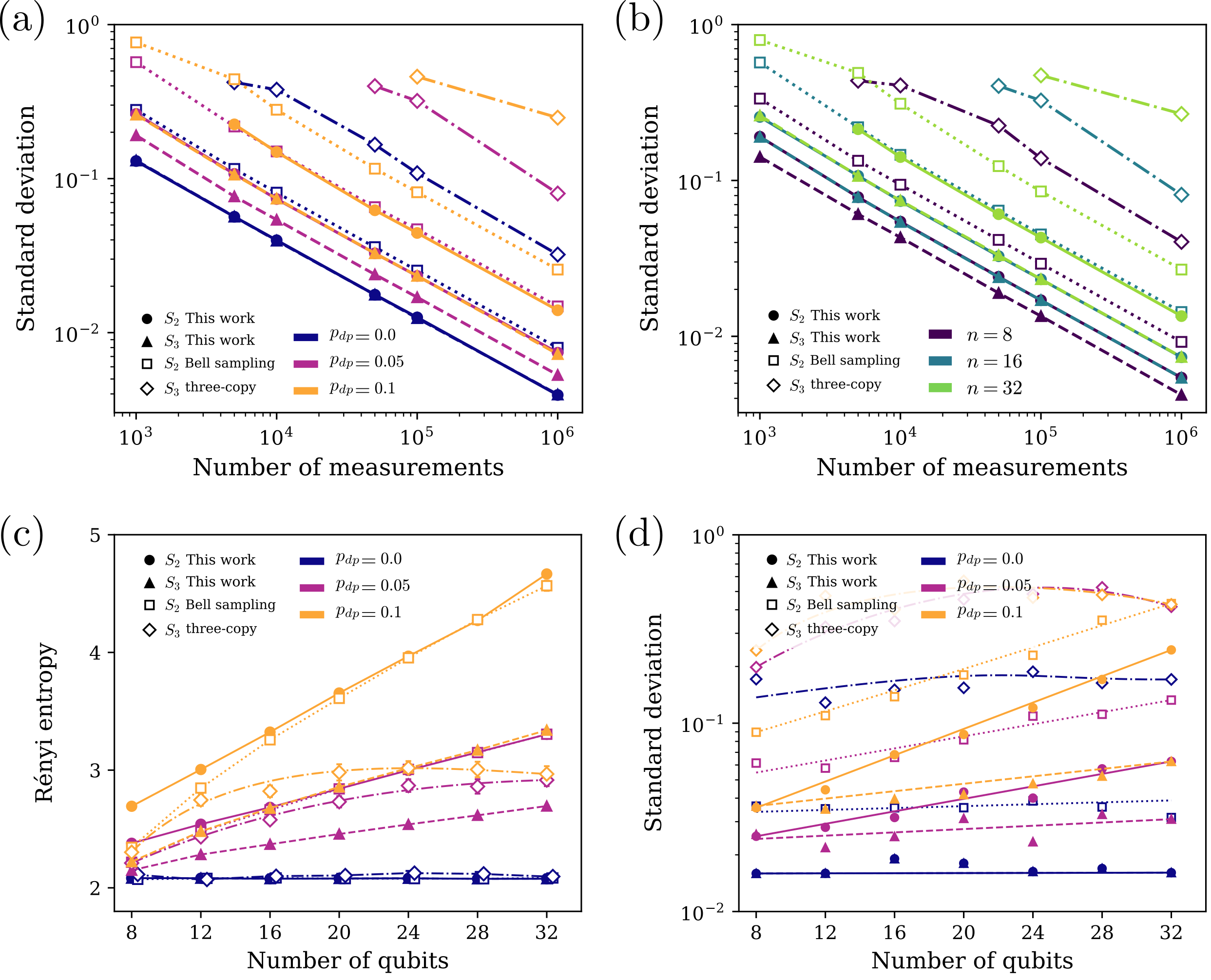}
\caption{Raw entropy estimates for random stabilizer states with $r = 3$ ebits
(Schmidt rank 8; exact $S_2 = S_3 = 3\ln 2$), with local depolarizing noise of probability $p_{\rm dep}$ on every
qubit of each copy. The measurement circuits are noiseless.
(a),(b)~Standard deviation of the estimates versus the number of measurements, from binomial
resampling and averaged over 20 random states: (a)~for $N = 16$ and several $p_{\rm dep}$, (b)~for several $N$
at $p_{\rm dep} = 0.01$. Points are omitted where the estimate is undefined (zero counts, or a non-positive Bell
or three-copy mean) for more than $10\%$ of the resamples.
(c)~Mean entropy over 100 random states versus the number of qubits $N$, from $2\times10^{5}$
measurements per state, with error bars $\sigma/\sqrt{N_\mathrm{trials}}$.
(d)~Standard deviation $\sigma$ over these states. Lines are guides to the eye.}
    \label{fig:noise}
\end{figure}

This picture relies on three assumptions: errors are scrambled across the measured register by the circuit, they occur predominantly before or during $U^\dagger$ rather than near its end, and the noise is approximately unital. Errors occurring near the end of $U^\dagger$, as well as readout errors, are not scrambled and can map nearby bit strings to $0\cdots0$. Similarly, amplitude damping is non-unital and biases erroneous outcomes toward $0\cdots0$. On hardware, these effects are mitigated through readout-error correction, symmetry-based postselection, and Clifford calibration (Appendix~\ref{app:hardware}). The simulations in Fig.~\ref{fig:noise}, which apply depolarizing noise only to the prepared copies while keeping the measurement circuits noiseless, therefore probe the regime in which these assumptions hold. Within this regime, the rescaling has two consequences.

First, the estimated entropy acquires an additive shift,
\begin{equation}
  \tilde S_n \simeq S_n-\frac{\ln f}{c\,(n-1)}.
  \label{eq:shift}
\end{equation}
The shift is fixed by the circuit through $f$ and is independent of the entanglement spectrum of the target state. Entropy differences between states prepared by circuits of the same structure are therefore unaffected, and the shift depends only logarithmically on $f$. We test this for random stabilizer states with $r=3$ ebits across the cut, which are equivalent up to local Clifford unitaries to three Bell pairs ($S_2=S_3=3\ln2$), subject to local depolarizing noise of probability $p_{\rm dep}$ on every qubit (Fig.~\ref{fig:noise}). In this case $-\ln f\propto p_{\rm dep}N$, and Eq.~\eqref{eq:shift} predicts that the raw estimates increase linearly with the number of qubits $N$, as observed in Fig.~\ref{fig:noise}(c).

Second, the statistical error of Eq.~\eqref{eq:sigmaS} increases. Under $P\to fP$, the curves in Fig.~\ref{fig:noise}(a) retain their $N_{\rm sh}^{-1/2}$ scaling but are shifted upward by a factor of about $f^{-1/2}$ as the noise strength increases. Since $f$ decreases with the number of noisy qubits, the error also grows with system size at fixed entanglement, as shown in Fig.~\ref{fig:noise}(b), even though the ideal shot count in Eq.~\eqref{eq:bound} depends only on $S_n$. Noise thus reintroduces a dependence on system size, but through $f$ rather than through the entanglement.

Within the algorithm, $S_3$ is more robust than $S_2$. Estimating $S_2$ additionally requires the return test to succeed, so its success probability, $(\mathrm{Tr}\,\rho_A^2)^2$, never exceeds $\mathrm{Tr}\,\rho_A^3$ by the Cauchy--Schwarz inequality. Its circuit also contains an additional $U^\dagger$ and more measured qubits, which further lowers $f$. Accordingly, $S_3$ shows both the smallest shift in Fig.~\ref{fig:noise}(c) and the smallest statistical error in Figs.~\ref{fig:noise}(a),(b).

\begin{table*}[t]
\caption{Error-suppression, error-detection and error-mitigation techniques used in each experiment. The XXZ data were calibrated with a single Clifford
circuit instead of CDR (see Appendix~\ref{app:hardware}).}
\label{tab:mitigation}
\begin{tabular*}{\textwidth}{@{\extracolsep{\fill}}lccccccccc}
\hline\hline
 & \multicolumn{4}{c}{Suppression}
 & \multicolumn{3}{c}{Detection}
 & \multicolumn{2}{c}{Mitigation} \\
\cline{2-5}\cline{6-8}\cline{9-10}
Experiment
 & \shortstack{DD\\(XY4)} & \shortstack{Gate\\twirling}
 & \shortstack{Meas.\\twirling} & \shortstack{Closed-loop\\layout}
 & \shortstack{Parity\\checks} & \shortstack{Particle\\number}
 & \shortstack{Singlet\\parity}
 & \shortstack{Readout\\correction} & CDR \\
\hline
GHZ           & $\checkmark$ & $\checkmark$ & $\checkmark$ & $\checkmark$ & $\checkmark$ & $\times$ & $\checkmark$ & $\times$ & $\times$ \\
Magic witness & $\checkmark$ & $\checkmark$ & $\checkmark$ & $\times$ & $\checkmark$ & $\times$ & $\checkmark$ & $\checkmark$ & $\checkmark$ \\
Dual-unitary  & $\checkmark$ & $\checkmark$ & $\checkmark$ & $\times$ & $\checkmark$ & $\times$ & $\checkmark$ & $\checkmark$ & $\checkmark$ \\
XXZ           & $\checkmark$ & $\checkmark$ & $\checkmark$ & $\times$ & $\checkmark$ & $\checkmark$ & $\checkmark$ & $\checkmark$ & $\times$ \\
\hline\hline
\end{tabular*}
\end{table*}

Bell sampling lacks this structure. Its measurement circuit is independent of $U$, and the purity is obtained as the average of a $\pm1$ variable over all measured bit strings~\cite{GarciaEscartin2013}. Noise drives each copy toward the maximally mixed state, which adds a state-dependent offset to the estimated purity, and errors in the Bell measurement reduce the average further~\cite{Huggins2021,Koczor2021}. Since the signal is a small mean of a variable with unit variance, its relative error grows faster with decreasing fidelity than in our algorithm, which counts a single outcome. At large $p_{\rm dep}$, the finite-sample estimate of the purity can even become negative, which explains the large spread of the Bell-sampling results over random states in Fig.~\ref{fig:noise}(d).

\section{Experimental details}
\label{app:hardware}
All experiments were carried out on \texttt{ibm\_aachen}, a 156-qubit superconducting processor accessed through
the IBM Quantum platform \cite{IBMQuantum}. The device is built from fixed-frequency transmon qubits on a heavy-hex
lattice, with CZ as its native two-qubit gate. During the experiments, its median coherence times ($T_1$, $T_2$)
were approximately $200~\mu$s, its single- and two-qubit gate fidelities exceeded $99.9\%$ and $99\%$,
respectively, and its median readout error was about $0.72\%$. Each circuit was executed with $50\text{k}-100\text{k}$ shots in the
GHZ experiments and with $20\text{k}$ shots in the magic-witness, XXZ and dual-unitary experiments; the same
number of shots was used for our algorithm and for Bell sampling. 

Table~\ref{tab:mitigation} summarizes the error-suppression, error-detection, and error-mitigation techniques applied in each experiment, which are described in detail below.

\emph{1. Error suppression.}
To protect idle qubits during execution, we applied dynamical decoupling (DD)~\cite{Viola1999,Ezzell2023} using the XY4 sequence. This sequence refocuses dephasing and is robust against pulse imperfections, which is particularly important for the long idle periods that occur during the sequential preparation of GHZ states. We further applied Pauli twirling to the two-qubit gates~\cite{Wallman2016}, which converts coherent errors into stochastic Pauli noise, and twirled the measurements~\cite{vandenBerg2022}, which makes the readout error of every qubit symmetric. Each circuit was executed with 32 random twirling instances, with the shots divided equally among them.

\emph{2. Readout-error correction.}
We modeled readout errors as independent for each qubit~\cite{Bravyi2021,Nation2021}. Owing to measurement twirling, the assignment matrix of qubit $q$ is symmetric, with a flip probability $e_q=\tfrac12\big(p^{(q)}_{1|0}+p^{(q)}_{0|1}\big)$ taken from the device calibration at the time of the job. The measured distribution was then corrected with the inverse of the tensor product of these matrices.

\emph{3. Symmetry-based postselection.}
We discarded every shot incompatible with a symmetry of the noiseless circuit~\cite{BonetMonroig2018,McArdle2019}. For our algorithm, we used all parity checks satisfied by the ideal output distribution, which we identified by Gaussian elimination over $\mathrm{GF}(2)$. For each compiled circuit, these checks are constructed from the union of the ideal output supports of the target circuit and its Clifford calibration circuits. This ensures that identical checks are applied to the target and all calibration circuits, preventing bias in the calibration due to stricter postselection. For the Clifford GHZ circuits, these checks are the $Z$-type stabilizers of the final state and follow directly from its stabilizer tableau~\cite{Gottesman1997,Aaronson2004}. In the number-conserving XXZ circuits, every valid outcome contains exactly $N$ excitations across the $2N$ measured qubits, with $N/2$ excitations in each copy, after undoing the known N\'eel-state preparation gates. The excitation number in each individual register can vary, so this constraint defines a single global symmetry check. All shots that violated this constraint are discarded. For Bell sampling, the state of the two identical copies is symmetric under the swap of all qubit pairs. Outcomes with an odd total number of singlets therefore have zero ideal probability and were discarded.

\emph{4. Clifford calibration.}
Setting the non-Clifford angles of a circuit to multiples of $\pi/2$ yields a Clifford circuit whose exact output can be computed efficiently~\cite{Aaronson2004} and which has the same compiled structure, including all two-qubit gates, as the original circuit. Using one such circuit, we rescaled each measured probability as $P_\mathrm{corr}=P\,P^\mathrm{ideal}_\mathrm{C}/P^\mathrm{meas}_\mathrm{C}$~\cite{Urbanek2021}, where the subscript C refers to the Clifford circuit. In the magic-witness and dual-unitary experiments, several Clifford points with different ideal values were available. There, we instead used Clifford data regression (CDR)~\cite{Czarnik2021,Strikis2021}, fitting the line $P^\mathrm{ideal}=aP^\mathrm{meas}+b$ through the Clifford points of the same compiled circuit, which corrects a noise-induced offset in addition to the overall scale. Both calibrations were applied after readout correction and postselection. In the XXZ experiment, all Clifford points of the circuit have the same ideal value, making a linear fit ill-defined. We therefore use single-circuit rescaling, with the Clifford circuit obtained by setting the gate angles to $\pi/2$. Since the GHZ circuits are themselves Clifford, no calibration is required. For these circuits, we report the estimates after postselection but without readout correction, as applying readout correction to the postselected distribution leads to over-correction and produces a spurious negative non-flatness.

\emph{5. Pipeline and error bars.}
The mitigation steps were applied in the following order: readout-error correction, symmetry-based postselection, and Clifford calibration. Statistical error bars were estimated from 100 bootstrap resamples of the raw measurement counts, with the full analysis pipeline repeated for each resample. This procedure accounts for both the reduced number of shots after postselection and the uncertainty associated with the calibration.

\section{Postselection and compilation}
\label{app:compilation}
\begin{figure}
     \centering
     \includegraphics[width=0.99\linewidth]{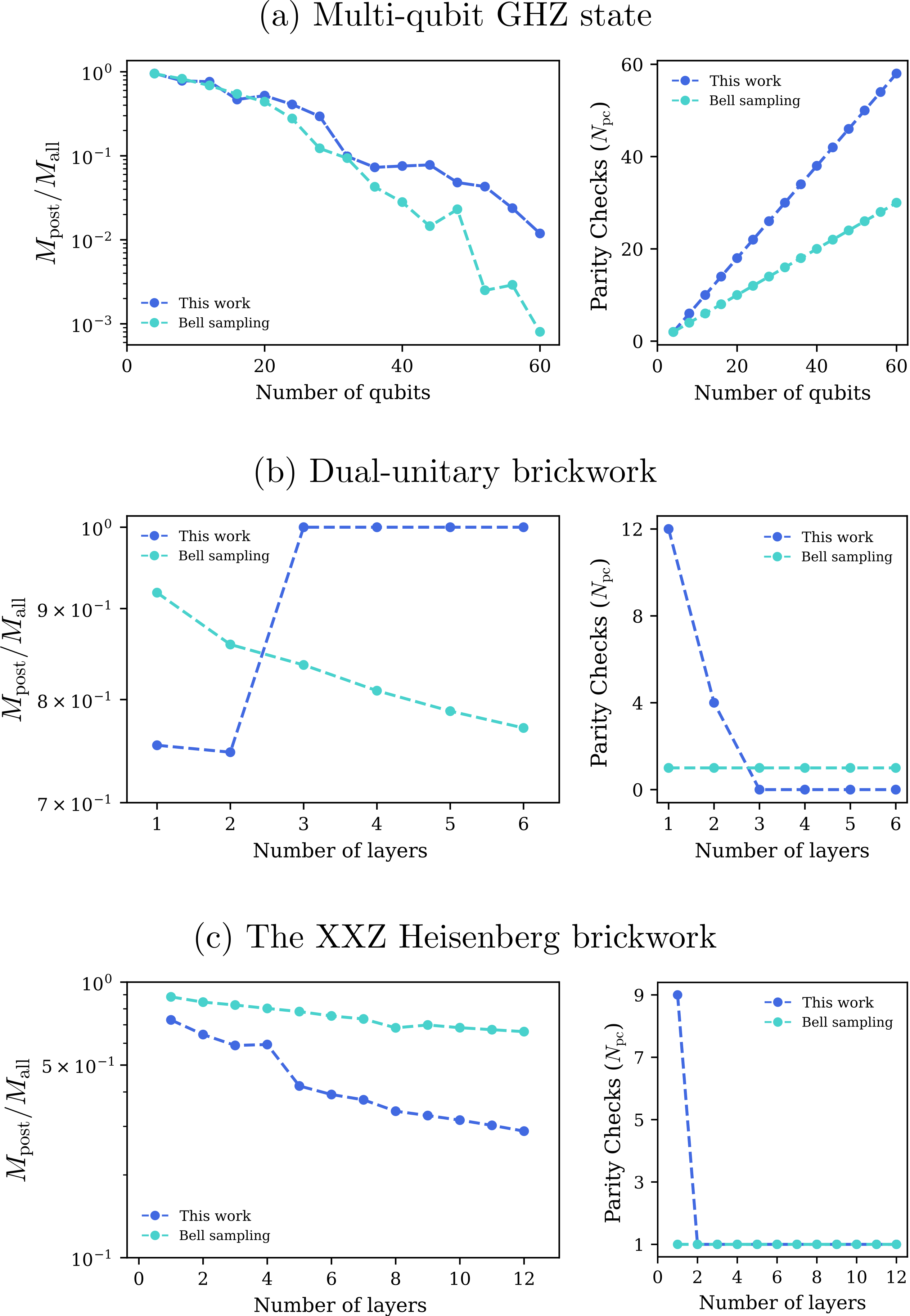}
     \caption{Postselection statistics of the hardware experiments for our algorithm and Bell sampling. Left panels show the fraction of measurements kept after postselection, $M_{\rm post}/M_{\rm all}$. Right panels show the number of independent symmetry checks $N_{\rm pc}$ used for postselection. Results are plotted as a function of (a) the number of qubits per circuit for GHZ states, and of the number of layers for (b) dual-unitary brickwork circuits and (c) XXZ Heisenberg brickwork circuits.}
     \label{fig:postselection}
 \end{figure}

\paragraph{Postselection statistics.}
Postselection on symmetries of the noiseless circuit (Appendix~\ref{app:hardware}) requires no
additional circuit runs, since the checks are evaluated on the measured bit
strings. It removes the bias caused by detected errors at the price of
discarding the corresponding shots, so that the effective number of shots is
reduced by the kept fraction $M_{\rm post}/M_{\rm all}$. Figure~\ref{fig:postselection}
shows this fraction together with the number of independent checks $N_{\rm pc}$
for the three hardware experiments.

For the GHZ states, the number of parity
checks grows linearly with system size for both methods, and our algorithm has
about twice as many checks as Bell sampling (see Fig.~\ref{fig:postselection}(a) for details). Since the GHZ state is a
stabilizer state, almost every error that changes the outcome violates at least
one check, which explains the accurate estimates in Fig.~\ref{fig:ghz}. The kept
fraction decreases with system size because the number of noisy gates grows,
and it sets the practical limit of the experiment. Despite its larger number of
checks, the algorithm keeps more shots than Bell sampling at all large sizes, by
more than an order of magnitude at $2N=60$ qubits ($1.2\times10^{-2}$ compared
with $8\times10^{-4}$). This reflects the smaller number of two-qubit gates of
the algorithm in the closed-loop layout.

For the brickwork circuits, the available checks depend on the structure of the
ideal output. In the dual-unitary circuit (see Fig.~\ref{fig:postselection}(b)), the
algorithm has 12 and 4 parity checks for $L=1$ and $2$, but none for $L\ge3$,
where all shots are kept and the accuracy relies on the Clifford calibration
alone. Bell sampling has a single check, the singlet parity, at all depths. In
the XXZ circuit (see Fig.~\ref{fig:postselection}(c)), the algorithm has 9 parity
checks for $L=1$ and particle-number conservation for $L\ge2$, which is counted
as a single check. Its kept fraction is lower than that of Bell sampling,
decreasing to about $0.37$ at $L=12$, compared with about $0.67$. This does not
indicate a disadvantage: particle-number conservation detects a much larger
fraction of errors than the singlet parity, which is insensitive to about half
of them, so that more erroneous shots are removed before the estimate is
formed.

\paragraph{Compilation complexity and qubit connectivity.}
On the heavy-hex lattice of \texttt{ibm\_aachen}, gates between distant
qubits require SWAP routing. The compiled cost of a circuit therefore depends
on how well it matches the coupling map, and in this respect our
algorithm and Bell sampling differ strongly.
 
Based on the algorithm scheme, for a one-dimensional nearest-neighbor circuit
$U$ of depth $d_U$ on $N=N_A+N_B$ qubits, with the two copies placed on an
open chain in the order $A_0B_0A_1B_1$, the preparation of each copy is local,
while the node register $(A_1,B_0)$ and the return register $(A_0,B_1)$
combine blocks that are about $N$ sites apart. Only the gates of $U^\dagger$
that cross the $A|B$ cut become long range, each requiring $O(N)$ SWAP gates.
For a brickwork circuit with one cut-crossing gate per layer, the routing
overhead is thus $O(N d_U)$, and for the GHZ circuit, which has a single
cut-crossing gate, it is only $O(N)$. In Bell sampling, the $N$ measured
pairs $(i,N+i)$ are each separated by $N$ sites, so the Bell measurement
requires $O(N^2)$ SWAP gates and depth $O(N)$, independently of $U$.
Interleaving the two copies makes the Bell measurement local but turns every
gate of $U$ into a next-nearest-neighbor gate, at a cost of $O(N d_U)$.
 
\begin{figure*}
    \centering
    \includegraphics[width=\linewidth]{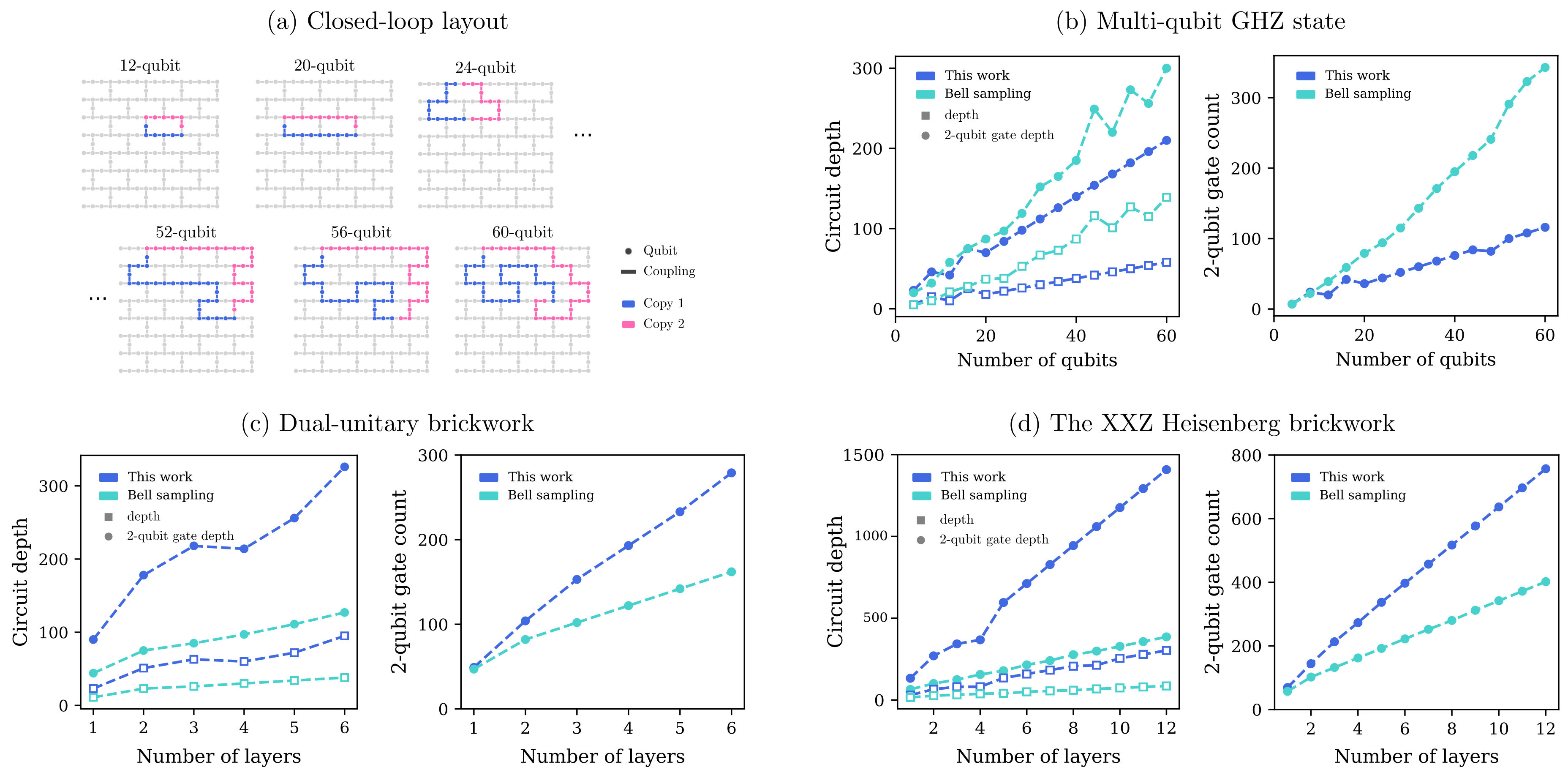}
    \caption{Compilation cost on the heavy-hex lattice of \texttt{ibm\_aachen}. (a) Closed-loop layout for the GHZ state: the two copies (blue, pink) are placed on a closed loop of qubits, so every gate of the algorithm, including the return test, acts on neighboring qubits. (b)--(d) Circuit depth, two-qubit-gate depth and two-qubit gate count of the compiled algorithm and
Bell-sampling circuits for (b) GHZ states versus the number of qubits, (c) the dual-unitary and (d) the XXZ brickwork versus
the number of layers. With the closed-loop layout the algorithm needs fewer gates than Bell sampling, whose
measurement couples distant qubit pairs.}
    \label{fig:complexity}
\end{figure*}

Closing the chain into a ring of $2N$ qubits, built on the heavy-hex lattice
from adjacent hexagonal cycles, makes the four blocks cyclically adjacent, so
that both the node register and the return register occupy a contiguous arc
of the ring (as illustrated in Fig.~\ref{fig:complexity}(a)). For the GHZ state, which is
symmetric under any permutation of its qubits, $U^\dagger$ can be applied
along each arc in physical order, and every gate of the algorithm, including
the return test, acts on neighboring qubits. No SWAP gates are needed,
whereas for a general $U$ the cut-crossing gates still require routing. The
resulting advantage of the algorithm is therefore due to connectivity rather
than intrinsic to the method.
 
Figure~\ref{fig:complexity}(b)--(d) shows the depth, two-qubit depth and
two-qubit gate count of the circuits compiled with the Qiskit
transpiler. For the GHZ states (see Fig.~\ref{fig:complexity}(b) for details),
the closed-loop layout gives the algorithm markedly fewer two-qubit gates and
a smaller depth than Bell sampling. For the dual-unitary and XXZ brickwork circuits
(see Fig.~\ref{fig:complexity}(c),(d) for details), the circuits were compiled with the
default layout and routing of the transpiler. Here the algorithm contains two
applications of $U^\dagger$ in addition to the two preparations, so its cost
grows with the number of layers about twice as fast as that of Bell
sampling, whose routing overhead is a constant offset for fixed $N$.
 
\bibliography{refs}
\end{document}